\documentclass[5p,fleqn,sort&compress,numafflabel]{elsarticle}
\usepackage[T1]{fontenc}
\usepackage[utf8]{inputenc}
\usepackage{lmodern}
\usepackage{textcomp}
\usepackage{textgreek}
\usepackage{amsmath}
\usepackage{graphicx}
\usepackage[font=small,labelfont=bf,labelsep=period]{caption}
\usepackage[final]{microtype}
\usepackage[colorlinks=true,linkcolor=blue!50!black,citecolor=blue!50!black,urlcolor=blue!50!black]{hyperref}
\hypersetup{pdftitle={Origin of modulus reduction and Bauschinger effect in dual-phase steels},
 pdfauthor={Junhe Lian, Minh Hoang Tran, Rongfei Juan, Simon Vitzthum},
 pdfsubject={Preprint submitted to CIRP Annals},
 pdfkeywords={Forming, Springback, Bauschinger effect, Crystal plasticity, Dual-phase steel}}

\journal{CIRP Annals}

\begin{document}

\begin{frontmatter}

\title{Origin of modulus reduction and Bauschinger effect in dual-phase steels\tnoteref{t1}}
\tnotetext[t1]{Submitted by Gerhard Hirt (1), Aachen, Germany.}

\author[a,b]{Junhe Lian\corref{cor1}}
\ead{junhe.lian@ibf.rwth-aachen.de}
\cortext[cor1]{Corresponding author.}
\author[a]{Minh Hoang Tran}
\author[b]{Rongfei Juan}
\author[c,d]{Simon Vitzthum}

\address[a]{Institute of Metal Forming, RWTH Aachen University, Germany}
\address[b]{Department of Energy and Mechanical Engineering, Aalto University, Finland}
\address[c]{ZwickRoell GmbH \& Co.\ KG, Ulm, Germany}
\address[d]{Chair of Metal Forming and Casting, Technical University of Munich, Germany}

\begin{abstract}
Springback of advanced high-strength steels is affected by the modulus reduction and the Bauschinger effect, whose mechanisms are debated. This study tests whether microstructure-induced internal stresses alone explain both in dual-phase steels. A full-field crystal plasticity model without back stress or damage, calibrated by in situ diffraction under monotonic loading only, predicts unloading and reverse loading closely, except for the first unloading. Lever rules of force balance and strain compatibility show that the internal stresses between the phases set the Bauschinger effect, whereas the modulus reduction stems mainly from early reverse yielding of ferrite, enabled by its stress scatter.
\end{abstract}


\end{frontmatter}

\section{Introduction}

With the significant recent development of advanced high-strength steels (AHSS), tensile strength going beyond even 2~GPa \cite{r1}, springback has grown as well and has become a major cause of dimensional deviations of formed parts \cite{r2,r3}. Among several factors on which springback depends, such as plastic anisotropy, two phenomena attracted tremendous attention: i) Bauschinger effect, i.e., yielding below the previous flow stress after a load reversal, as in bending and unbending over a die radius, and ii) modulus reduction, i.e., the decrease of the chord modulus, the mean slope of the unloading curve, with the plastic strain (Fig.~1). Neglecting the modulus reduction alone can cause springback errors of 10 to 20\% \cite{r4}, while, for a dual-phase (DP) steel, a model that describes the Bauschinger effect reduced the error of the predicted sidewall curl in U-draw bending from 11\% to 2\% \cite{r5}.

To avoid such errors, forming simulations describe both phenomena by phenomenological models. Kinematic hardening captures the Bauschinger effect by a back stress that shifts the yield surface, as in the two-surface model \cite{r6}. The modulus reduction is captured by a chord modulus that decays with the plastic strain to a saturation value \cite{r7}. The parameters of these models, however, must be identified by cyclic tension--compression and loading--unloading tests for each material \cite{r3,r8}.

Despite the success of these models, the mechanisms behind both phenomena remain debated, and explanations exist on every length scale (Fig.~1). Damage can be regarded as the cause of the modulus reduction, as voids reduce the load-bearing cross-section and thus the stiffness \cite{r9,r10}. On the scale of the microstructure, hard and soft regions, such as phases \cite{r11} or differently oriented grains \cite{r12}, carry different stresses. These internal stresses can drive the soft regions into reverse yielding during unloading, so that plastic strain adds to the elastic recovery and the chord modulus falls. On the same scale, twins formed under load in magnesium alloys shrink during unloading and add a recoverable strain \cite{r13}. On the scale of dislocations, pile-ups and cell walls store a back stress that assists reverse glide \cite{r4,r14}. Dislocation segments bowed out between pinning points also return upon unloading and add a recoverable strain \cite{r15,r16}.

\begin{figure}[!tb]
\centering
\includegraphics[width=\columnwidth]{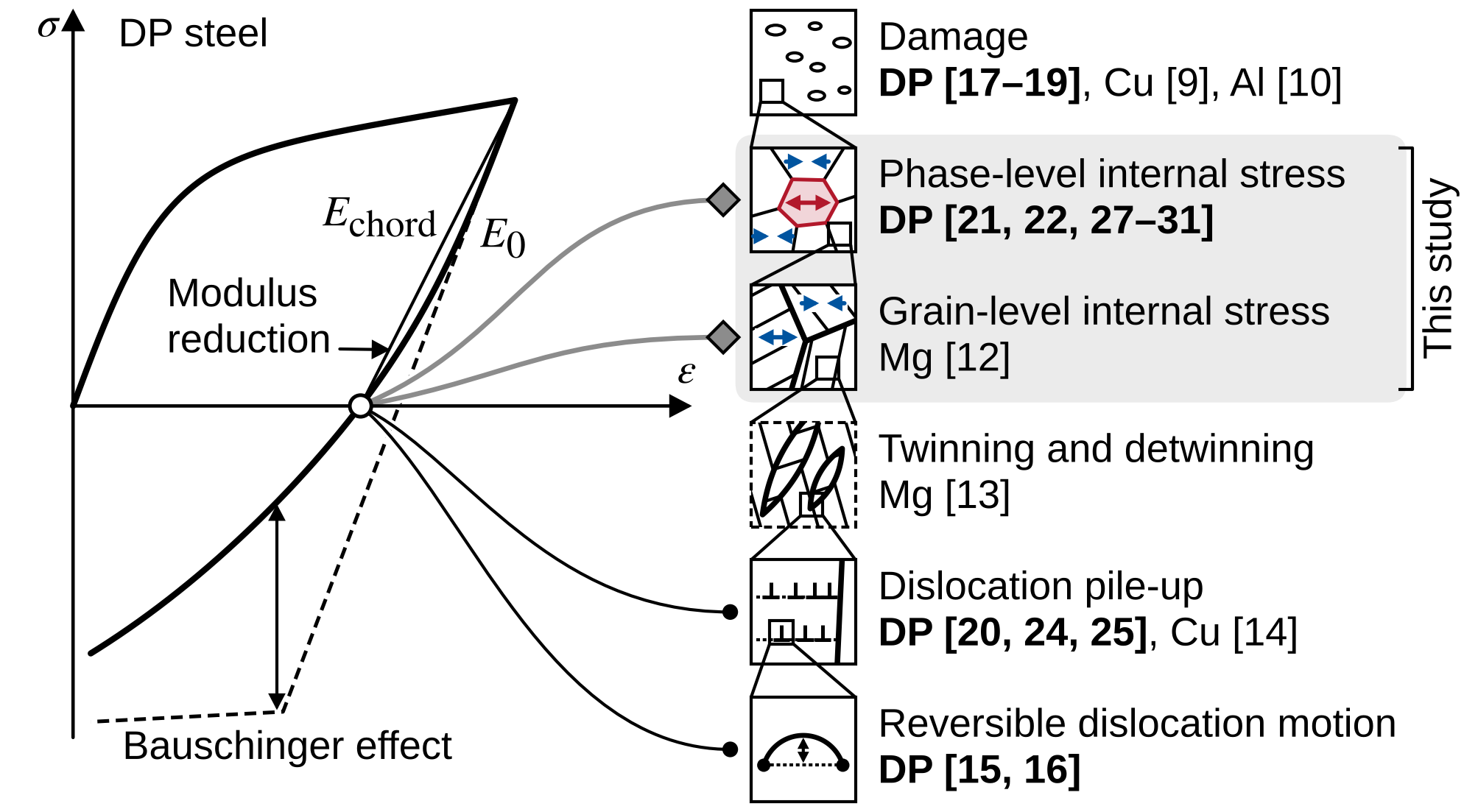}
\caption{Schematic drawing of modulus reduction (with the chord modulus $E_{\mathrm{chord}}$ and the initial Young’s modulus $E_{\mathrm{0}}$) and Bauschinger effect of metallic materials and the mechanisms discussed in the literature.}
\label{fig:1}
\end{figure}

Even for DP steels alone, with hard martensite embedded in soft ferrite, the explanations diverge into three views: i) damage, ii) dislocation mechanisms, and iii) internal stresses between the phases. For the first, the modulus reduction of a DP590 steel was taken as a measure of damage \cite{r17}, whereas voids affected the stiffness of a DP800 steel less than plasticity did \cite{r18}. For the second, pile-ups that form during loading and relax during unloading were observed in situ \cite{r20}. For the third, the in situ diffraction experiments of Vitzthum et~al.~\cite{r21} showed ferrite under compression and martensite under tension after unloading. These internal stresses were proposed as one of the main drivers of both phenomena, and the ferrite lattice strains even indicated reverse yielding before zero stress \cite{r22}. Each diffraction peak, however, gives only the mean lattice strain of the grains oriented for diffraction, whereas the stress scatter among and inside the grains broadens the peak \cite{r23}. Based on the experimental data, the stress in the other grains and its scatter remain unknown.

The microstructure models, which could separate these contributions, show the last two views. Crystal plasticity models contain the internal stresses between ferrite and martensite by construction. Most of them still add a back stress on the slip systems \cite{r24,r25}, as the Bauschinger effect was poorly predicted without it \cite{r25} and as such back stresses were regarded as necessary for the equilibrium and compatibility between neighboring material points \cite{r26}. Kim et~al.~\cite{r27} assigned the Bauschinger effect primarily to the two phases and the work-hardening stagnation to a pile-up back stress. Models with isotropic hardening of both phases underestimated the Bauschinger effect \cite{r28}. Recently, a mean-field model without an explicit back stress, built for the springback simulation of a DP980 steel, reproduced the Bauschinger effect and the trend of the chord modulus \cite{r31}. Its phase parameters, however, were identified from all tests, including the tension--compression tests. Its elastic constants were adjusted to the measured chord modulus, and each grain carries a single stress. Hence, although the internal stresses are acknowledged, it remains open whether they are insufficient or only represented too coarsely.

This study, therefore, aims to establish the origin of the modulus reduction and the Bauschinger effect of DP steels using a rigorous numerical method. The hypothesis is that both phenomena are controlled dominantly by the internal stresses between and inside the phases, without any back stress from dislocations. For this purpose, a full-field crystal plasticity model of a DP1000 steel, which resolves the stress at every point of every grain, is kept free of damage, back stress, and reversible dislocation motion. It is calibrated only by the macroscopic stress and the lattice stresses of both phases under monotonic loading \cite{r21}, and the unloading, reloading, and reverse loading are then predicted without adjustment. The prediction thus stems from the internal stresses alone. Finally, the resolved stress fields are used to follow the soft ferrite through unloading and reversal and to relate both phenomena, by two simple rules of force balance and strain compatibility, to the moment the ferrite yields in reverse, which gives conceptual insights into the origin of the two phenomena.

\section{Material and in situ experiments}

The material of this study is a cold-rolled DP1000 sheet of 1.5~mm thickness, with 60.9\% ferrite and 39.1\% martensite. The mechanical testing program consisted of monotonic tensile tests, cyclic tensile tests with four unloading--reloading cycles, and tension--compression tests \cite{r21,r22}. All tests were carried out in situ under quasi-static conditions on flat specimens along the rolling direction at PETRA III at DESY. A flat-panel detector recorded the Debye--Scherrer rings of the high-energy X-ray beam transmitted through the specimen, from which the lattice strains and stresses for each phase were calculated. The \{211\} reflection is used for both phases, as it is hardly affected by intergranular strains \cite{r22}.

The monotonic tensile test, with its \{211\} lattice stresses of both phases, is employed for the parameter calibration, while the cyclic tensile test and the tension--compression test serve only for the model validation. The cyclic tensile test quantifies the modulus reduction by the chord modulus $E_{\mathrm{chord}}$, and the tension--compression test quantifies the Bauschinger effect.

\section{Crystal plasticity model}

To resolve the stress at every point, a full-field crystal plasticity model uses a synthetic microstructure, the representative volume element (RVE), generated as in \cite{r32} by DREAM.3D \cite{r33} from the electron backscatter diffraction statistics of both phases. The RVE has an edge length of 19.2~\textmu{}m and 96\textsuperscript{3}~voxels (Fig.~2a).

The phenomenological power law of DAMASK \cite{r34} is employed for both phases with the 12 \{110\} and 12 \{211\} slip systems. The key constitutive equations are the classic phenomenological formulation of crystal plasticity, as referred to in prior work \cite{r32}.

\begin{figure}[!tb]
\centering
\includegraphics[width=\columnwidth]{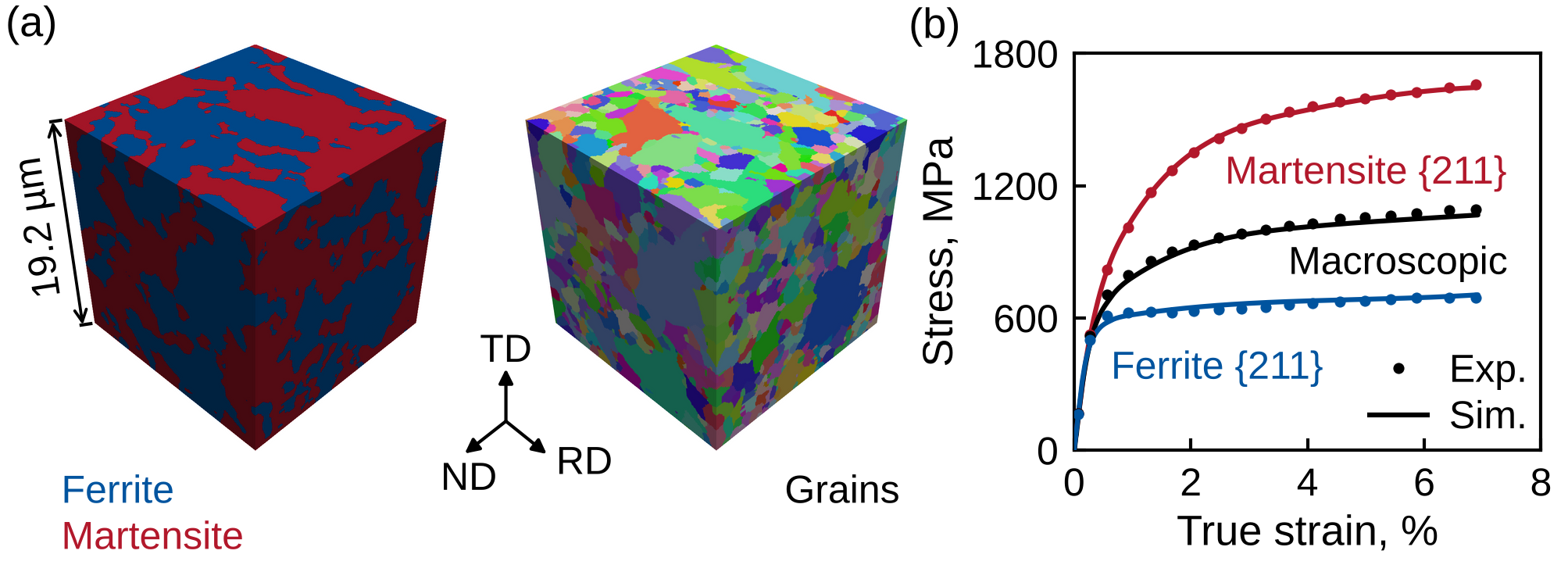}
\caption{Synthetic microstructure and parameter calibration: (a) phases and grains of the RVE with the rolling, transverse, and normal directions (RD, TD, ND) and (b) macroscopic stress and \{211\} lattice stresses under tensile loading from the experiment \cite{r21} and the calibrated simulation.}
\label{fig:2}
\end{figure}

The model contains neither a back stress nor damage. Each phase has six parameters. As all tests are quasi-static, the reference slip rate of 0.001~s\textsuperscript{\textminus{}1} and the rate sensitivity of 0.05 follow \cite{r32}. The remaining four, the initial slip resistance and three hardening parameters, are calibrated by the monotonic tensile test, with elastic constants matching the measured initial Young’s modulus.

The parameters of both phases are identified simultaneously by a modified differential evolution algorithm \cite{r35,r36}. The simulated lattice stresses are obtained by virtual diffraction from the grains whose \{211\} plane normals lie close to the loading direction. This standard procedure is explained in detail in \cite{r10,r37}. The calibrated simulation reproduces the experiment closely (Fig.~2b). The macroscopic stress is met with an error of about 2.3\%. The model thus resolves how the load is shared between the phases, which is the basis for the predictions in Section~4.

\section{Results and discussion}

\subsection[Prediction of the modulus reduction and the Bauschinger effect]{Prediction of the modulus reduction and the\newline Bauschinger effect}

The model is applied to the two tests that did not enter the calibration. Fig.~3a compares the macroscopic stress--strain curves over all four unloading--reloading cycles. Apart from a slight underestimation of the hardening at large strains, the prediction follows the experiment throughout, including the strain remaining after each unloading. The lattice stresses are predicted with the same quality (Fig.~3b). At each unloading, the ferrite turns into compression, whereas the martensite remains in tension, as measured. The model thus also captures how the phases share the load during unloading and reloading.

The highlight of this validation is the enlarged fourth cycle (Fig.~3c). The prediction reproduces the hysteresis loop surprisingly well, with its curvature, nearly its full width, and its closure near the previous maximum stress. One shall note that this is a pure prediction, obtained with parameters calibrated only from monotonic loading.

The nonlinear unloading lowers the chord modulus (Fig.~3d), here normalized by the initial Young’s modulus $E_{\mathrm{0}}$ of the experiment and of the simulation, respectively. The chord modulus drops quickly in the first cycles and then saturates at a reduced level, with fairly good agreement between experiment and simulation. This indicates that the model captures the dominant mechanisms of modulus reduction. The underestimation at the first cycle points to a possible initial mismatch (Section~4.4).

From the tension--compression test (Fig.~4a), the material shows a strong Bauschinger effect, characterized by a very rounded transient and a permanent softening. Remarkably, the prediction is almost indistinguishable from the measurement over the entire reverse loading. The predicted lattice stresses come close to the measured ones at the maximum tensile and compressive stresses (Fig.~4b). After the tensile unloading (state~2), the ferrite is in compression and the martensite in tension, and after the compressive unloading (state~5), the other way round, as reported in \cite{r21}. In between, the two lattice stresses cross close to the point where both phases carry the same mean stress (state~3).

\begin{figure}[!tb]
\centering
\includegraphics[width=\columnwidth]{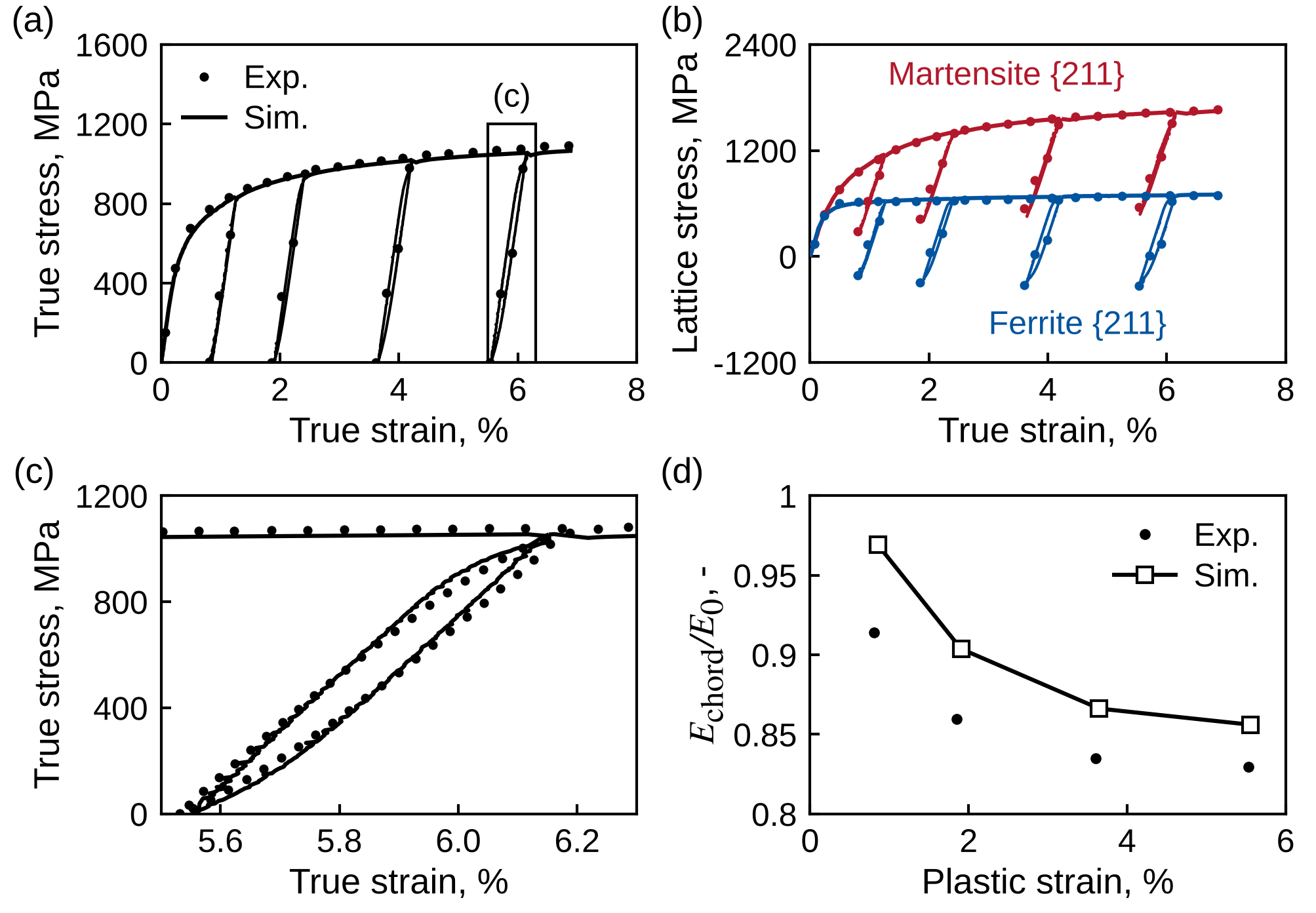}
\caption{Cyclic tensile test from the experiment \cite{r21} and the simulation: (a) macroscopic stress, (b) \{211\} lattice stresses of ferrite and martensite, (c) enlarged view of the fourth unloading--reloading cycle framed in (a), and (d) normalized chord modulus as a function of the plastic strain.}
\label{fig:3}
\end{figure}

\begin{figure}[!tb]
\centering
\includegraphics[width=\columnwidth]{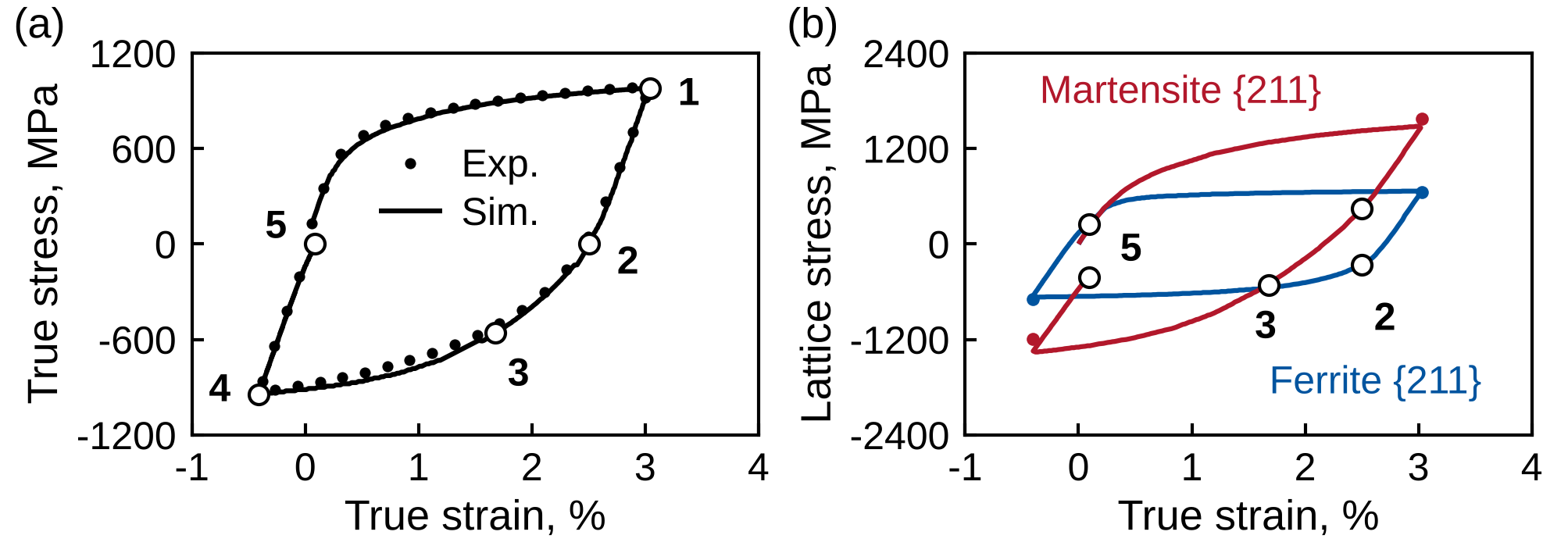}
\caption{Tension--compression test from the experiment \cite{r21} and simulation: (a) macroscopic stress with the states~1 to 5 evaluated in Fig.~5 and (b) \{211\} lattice stresses, predicted (lines, with states~2, 3, and 5 as circles) and measured at the maximum tensile and compressive stress (dots).}
\label{fig:4}
\end{figure}

\subsection{Stress distributions in the full field}

Fig.~5 shows the distributions of the axial stress in ferrite and martensite at five states of the tension--compression test (Fig.~4a), together with the macroscopic stress and the phase stresses, i.e., the mean axial stresses of the phases.

Under the maximum tensile stress (state~1), the martensite carries more than twice the stress of the ferrite, and the difference between the phase stresses is close to the macroscopic stress itself. Both distributions are also very broad and overlap, so that a considerable part of the martensite even carries less stress than a part of the ferrite. This indicates that the simple understanding of two phases with only two stresses is far from the resolved state.

After unloading to zero stress (state~2), almost the entire ferrite is in compression and most of the martensite in tension. About a quarter of the martensite is in compression as well, and the ferrite distribution has become narrower and higher. As the ferrite grains of the model are elastically nearly isotropic, an elastic unloading would essentially shift this distribution. The narrowing is therefore unexpected and is further analyzed in Section~4.3.

The most interesting moment is reached under reverse loading, when the macroscopic stress and both phase stresses coincide (state~3). The internal stress between the phases has vanished, and both distributions are the narrowest of all states. The scatter of both phases has shrunk to about half of its value under load. With further compression, the internal stresses build up again with the opposite sign, and states~4 and 5 almost mirror states~1 and 2.

The full field also shows how well the \{211\} lattice stresses of Fig.~4b represent the phases. They agree closely with the phase stresses, and only the martensite deviates slightly at states~2 and 3. One reflection thus represents the phase stress, which supports the evaluation of the internal stresses by diffraction \cite{r21} and the calibration of Section~3. The scatter inside the phases, however, a standard deviation of about 40\% of the ferrite phase stress under load, cannot be captured by the diffraction method \cite{r23}.

\begin{figure}[!tb]
\centering
\includegraphics[width=\columnwidth]{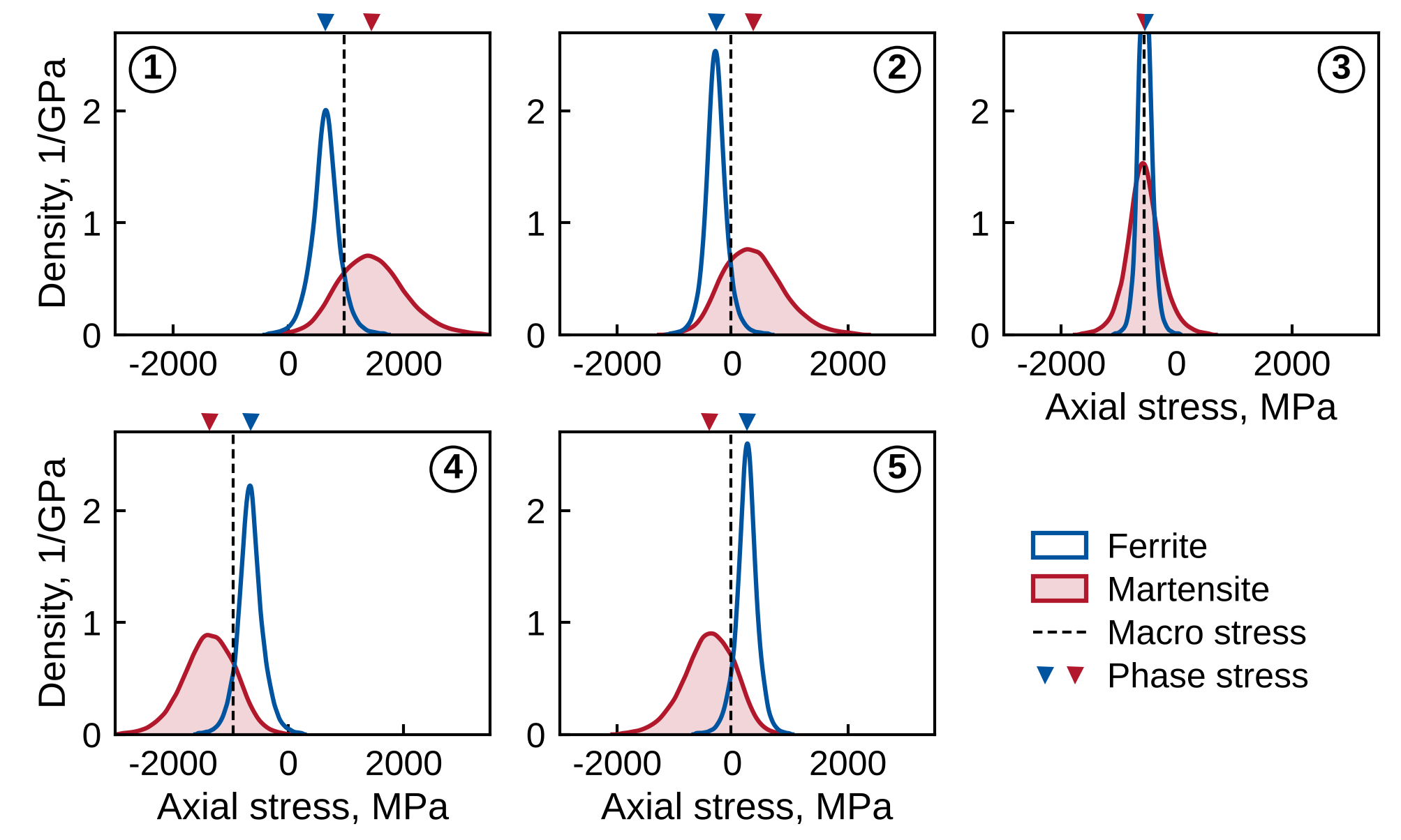}
\caption{Distributions of the axial stress in ferrite and martensite over the RVE at the states of Fig.~4a: maximum tensile stress (1), zero stress after tension (2), equal phase stresses (3), maximum compressive stress (4), and zero stress after compression (5).}
\label{fig:5}
\end{figure}

\subsection{Origin of modulus reduction and Bauschinger effect}

The full field revealed large internal stresses between the phases, which are regarded as a main origin of both phenomena \cite{r11,r22}. How they produce the modulus reduction remains unclear, and so does the narrowing of the ferrite distribution during unloading. This section, therefore, aims at a simplified but conceptual understanding of both phenomena, using the observations in Section~4.2 for a soft and a hard phase (Fig.~6).

Compare a soft medium with embedded hard domains to a homogeneous material with the same macroscopic stress--strain curve, both loaded in tension (state~1 in Fig.~6). The homogeneous material carries a uniform stress and strain, whereas in the heterogeneous material, they partition between the phases. This partitioning is governed by two physical conditions: force balance and strain compatibility, which require the macroscopic stress and strain to be the volume average over the phases,

\begin{equation}
\begin{aligned}
\bar{\sigma} &= f_{\mathrm{S}}\langle\sigma\rangle_{\mathrm{S}} + f_{\mathrm{H}}\langle\sigma\rangle_{\mathrm{H}},\\
\bar{\varepsilon} &= f_{\mathrm{S}}\langle\varepsilon\rangle_{\mathrm{S}} + f_{\mathrm{H}}\langle\varepsilon\rangle_{\mathrm{H}},
\end{aligned}
\end{equation}

\noindent where $\bar{\sigma}$ and $\bar{\varepsilon}$ are the macroscopic stress and strain, $f_{\mathrm{S}}$ and $f_{\mathrm{H}}$ the volume fractions with $f_{\mathrm{S}} + f_{\mathrm{H}} = 1$, and $\langle\sigma\rangle$ and $\langle\varepsilon\rangle$ the mean axial stress and strain of the soft (S) and the hard (H) phase.

As the volume fractions are constant, both relations of Eq.~(1) are lever rules. The macroscopic point always lies on the line between the points of the two phases, the lever line, and divides it in the inverse ratio of the volume fractions. By force balance, the macroscopic stress exceeds the stress of the soft phase by $\sigma_{\mathrm{int}} = f_{\mathrm{H}}(\langle\sigma\rangle_{\mathrm{H}} - \langle\sigma\rangle_{\mathrm{S}})$, the internal stress of the soft phase in composite models \cite{r14}, here taken as positive. The lever rules show that the internal stresses between the phases, so heavily considered in the literature, do not reduce the modulus by themselves. If both phases unload elastically with the same Young’s modulus, all three points move by the same vector, and the lever line is shifted without changing its length (dashed in Fig.~6). The unloading is then linear, regardless of how large the internal stresses are. A modulus reduction requires that a part of the material deforms plastically before zero stress.

Follow the dashed curves in Fig.~6 for the soft phase without scatter. With no back stress inside the phases, a region that has yielded under tension yields in reverse when its stress reaches the same magnitude in compression. As all stresses fall by the same amount, the soft phase yields in reverse once the macroscopic stress has fallen by twice the stress of the soft phase. Compared with the homogeneous material, the elastic range thus shrinks from twice the macroscopic stress to twice the stress of the soft phase, i.e., by twice the internal stress. Its center, the macroscopic back stress, moves from zero to the internal stress (bar in Fig.~6). For ferrite at about two-thirds of the macroscopic stress, twice its stress exceeds the macroscopic stress, so the reverse yielding starts after zero stress, with a sharp kink. The internal stress alone thus produces the Bauschinger effect, but no modulus reduction.

\begin{figure}[!tb]
\centering
\includegraphics[width=\columnwidth]{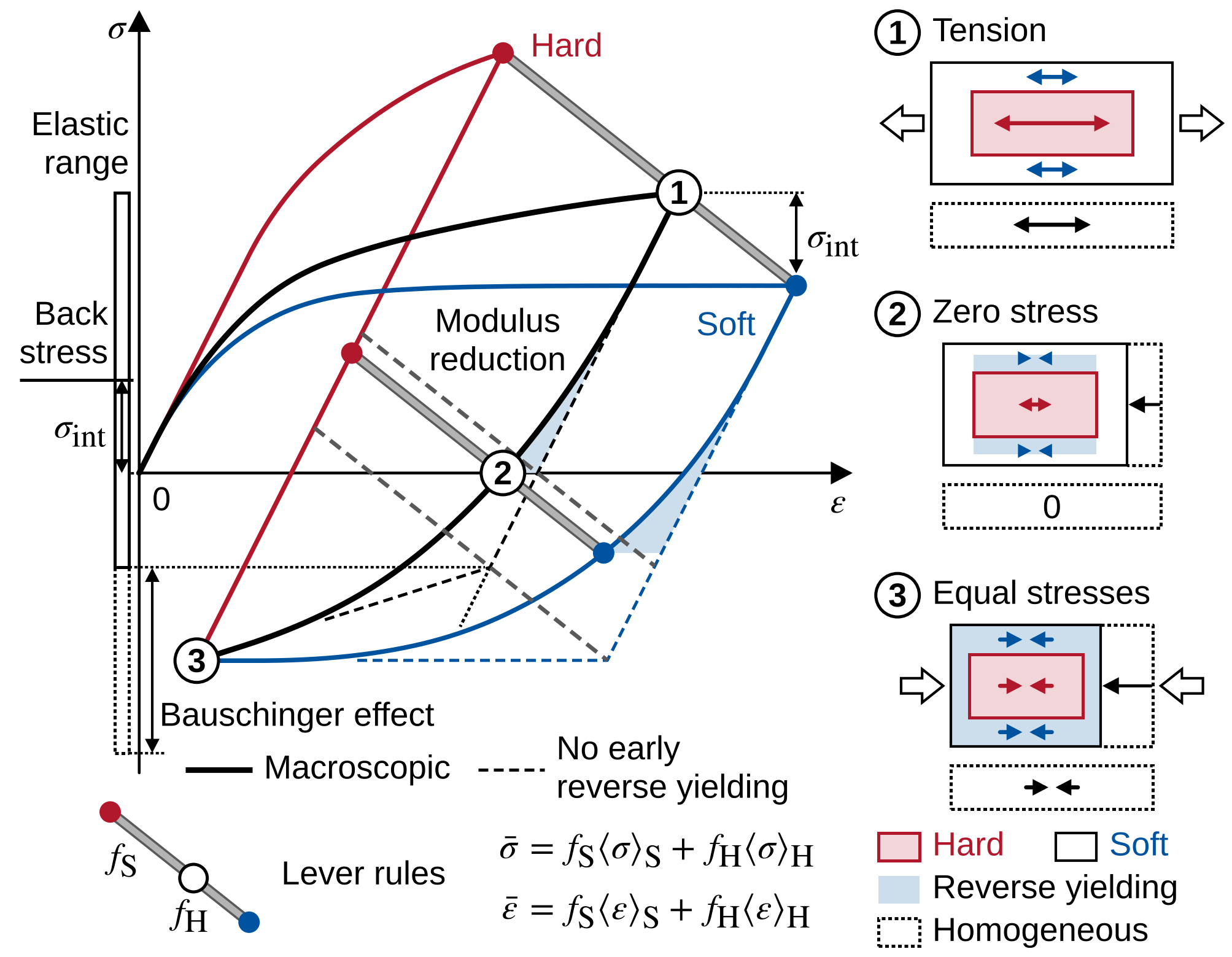}
\caption{Schematic for modulus reduction and Bauschinger effect for soft/hard phase materials (S and H) using lever rules compared with a homogeneous material.}
\label{fig:6}
\end{figure}

In the DP1000 steel, the measured back stress of 342~MPa at 0.2\% offset strain (Fig.~4a) is close to the internal stress of about 325~MPa in the ferrite of the model. The back stress thus stems mainly from the heterogeneous stress field. This also explains why the model calibrated by monotonic loading alone predicts the reverse loading.

The solid curves add the realistic scatter inside the soft phase. Until zero stress, the macroscopic stress falls by its full value, so that only regions carrying less than half of the macroscopic stress under load yield in reverse before zero stress. The internal stress brings the ferrite close to this threshold (for the DP1000 case, possibly below for other materials), but here only the scatter inside the ferrite leads to the reverse yielding before unloading to zero stress. About one-fifth of the ferrite lies below this threshold (Fig.~5). At state~2, the early reverse yielding of this share shortens the lever line. The resulting extra springback, the width of the light-blue area between the macroscopic curves, appears as the modulus reduction. The scatter also rounds the sharp kink and thus changes the shape of the Bauschinger effect, but hardly its magnitude, as the solid and dashed curves rejoin before state~3.

This mechanism agrees with the observations of Sections~4.1 and 4.2. The ferrite regions with the lowest stress, which would otherwise reach the highest compression, are stopped at their reverse yield stress, so that the ferrite distribution narrows from state~1 to 2 (Fig.~5). As the macroscopic stress rises while the ferrite lattice stress hardly changes (Fig.~2b), more of the ferrite is expected to fall below the threshold, so that the modulus reduction grows and saturates with hardening (Fig.~3d).

The heterogeneous stress field is the main origin of both phenomena. The internal stress between the phases sets the Bauschinger effect, whereas the scatter inside the soft phase enables its early reverse yielding and thus the modulus reduction.

\subsection[Implications for other materials and for forming simulations]{Implications for other materials and for forming\newline simulations}

The lever rules, and with them the mechanism in Fig.~6, require only hard and soft regions, not two phases. In a \textbeta{}-Ti alloy, hard particles were essential for deformation bands \cite{r38}, and precipitates may provide a similar strength contrast even in a single-phase matrix. In single-phase polycrystals without precipitates, the contrast stems only from grain-level heterogeneity, and the mechanism needs examination. Dislocation back stresses may then be needed, as kinematic hardening had to be added to the grain interactions for an austenitic steel \cite{r39} and single-phase metals \cite{r40}. At the low end of the contrast, the modulus reduction of 99.99\% copper during unloading was taken as a measure of ductile damage \cite{r9}. The mechanisms of Fig.~1 thus need not exclude each other but may dominate in different materials, depending on the contrast. Residual stresses from prior processes might also influence these phenomena and contribute to the underestimated modulus reduction at the first unloading.

For forming simulations, a microstructure model calibrated by monotonic loading could serve as a virtual laboratory for the macroscopic back stress and the chord modulus without cyclic tests, also for loading cases that cannot be tested.

\section{Conclusions}

In this study, a full-field crystal plasticity model of a DP1000 steel was calibrated by in situ diffraction under monotonic loading only and used to predict unloading and reverse loading. The key findings are: i) Internal stresses between and inside the phases explain the Bauschinger effect and the modulus reduction, since the model predicts both without back stress or damage. ii) The two phenomena have different sources within one heterogeneous stress field. The internal stress between the phases sets the Bauschinger effect and appears as the macroscopic back stress, whereas the stress scatter inside ferrite enables its early reverse yielding, which reduces the modulus. iii) This mechanism needs only hard and soft regions and dominates where their strength contrast is high, as in DP steels. Where it is low, dislocation mechanisms or damage may take over, so the three views need not exclude each other.

\section*{Declaration of interests}

The authors declare that they have no known competing financial interests or personal relationships that could have appeared to influence the work reported in this paper.

\section*{CRediT authorship contribution statement}

\textbf{Junhe Lian}: Conceptualization, Validation, Resources, Supervision, Project administration, Funding acquisition, Writing~-- original draft. \textbf{Minh Hoang Tran}: Methodology, Software, Investigation, Formal analysis, Visualization, Writing~-- review \& editing. \textbf{Rongfei Juan}: Investigation, Supervision, Writing~-- review \& editing. \textbf{Simon Vitzthum}: Investigation, Data curation, Writing~-- review \& editing.

\section*{Acknowledgments}

J.~Lian acknowledges funding from the European Research Council (ERC, HIGMAM, grant agreement No.~101078829). The authors thank C.~Hartmann and W.~Volk for valuable discussions.

\section*{Declaration of generative AI and AI-assisted technologies in the manuscript preparation process}

During the preparation of this work the authors used Claude (Anthropic) to improve the language and readability. After using this tool, the authors reviewed and edited the content as needed and take full responsibility for the published article.

\end{document}